# Cooling of the nuclear spin system in GaAs/AlGaAs semiconductor quantum dots by low-field optical pumping and adiabatic demagnetization

V. M. Litvyak[1], P. S. Bazhin[1], K. V. Kavokin[1], M. Morassi[2], A. Lemaitre[2], M. Vladimirova[3]

[1]Spin Optics Laboratory, St. Petersburg State University, St. Petersburg 198504, Russia

[2]CNRS-LPN Laboratoire de Photonique et de Nanostructures, Université Paris-Saclay, Route de Nozay, 91460 Marcoussis, France.

[3]Laboratoire Charles Coulomb, UMR 5221 CNRS/Université de Montpellier, F-34095 Montpellier, France

We present the results of a study of dynamic nuclear polarization in GaAs/AlGaAs quantum dots grown by filling self-assembled nanoholes. The three-stage experiment, including optical pumping in a longitudinal magnetic field, adiabatic demagnetization to zero field and re-magnetization of nuclear spins in a transverse magnetic field, evidences establishing of the spin temperature in the nuclear spin system within quantum dots. The spin temperature as low as 15 μK is reached. Thermodynamic and kinetic local fields, which characterize the impact of nuclear spin-spin interactions on adiabatic demagnetization and optical cooling of nuclear spins, respectively, are determined. The relation of their values is found to be different from that known for bulk GaAs.

## Introduction

An important motivation for studying electron and nuclear spin properties in quantum dots (QDs) of different compositions is the prospect of creating a qubit based on the spin state of an electron confined in all three spatial dimensions. Since the electron spin system is coupled to the nuclear spin system (NSS) by the hyperfine interaction, it is necessary to identify the main polarization and relaxation processes for both the electrons and the lattice nuclei. These processes can be studied using magneto-optical and electrical methods, as well as methods based on resonant absorption of an external oscillating field, such as electron paramagnetic resonance and optically detected nuclear magnetic resonance. The overall aim of these studies is to find ways to increase the electron spin coherence time, which is limited in part by interactions with nuclear spin fluctuations.

Dynamic nuclear polarization (DNP) in self-assembled semiconductor QDs is produced by optically pumping the structure with circularly polarized light. Owing to the strong localization of the electron spin in a QD, DNP is generated more efficiently than in bulk samples of the same isotopic composition. At low levels of nonresonant optical excitation, nuclear polarization can arise through the recombination of optically forbidden (“dark”) excitons [1, 2]. However, the process is most efficient when mediated by an electron in a singly charged QD.

The description of dynamic nuclear polarization in a singly charged QD, as in the vicinity of a shallow donor in n-GaAs, is based on the central spin model [3, 4, 5]. In this model, the spin of a localized electron is coupled to a large number of surrounding nuclear spins through the contact part of the hyperfine interaction. The model accounts for the transfer of polarization to the NSS through flip-flop transitions and for the mutual influence of the electron and nuclear spin systems through the Knight and Overhauser fields. The strength of the contact hyperfine interaction with each nucleus of a given isotope is proportional to the electron density at the corresponding lattice site. As a result, DNP can be highly nonuniform throughout the QD. One advantage of quantum dots for DNP is that a higher electron spin polarization can be achieved. In bulk n-GaAs, the electron polarization is limited to 50%, whereas resonant pumping of a single GaAs/AlGaAs QD allows nearly complete electron polarization.

In strain-free GaAs/AlGaAs QDs [6], the combination of high-power optical pumping and rapid electron tunneling yielded a record nuclear polarization of about 95% in a magnetic field of 10 T. That study also noted that the highest DNP was achieved in QDs grown by filling self-assembled nanoholes.

The nuclear spin system in semiconductor structures interacts weakly with the crystal lattice and in many cases can be characterized by a spin temperature different from the lattice temperature [7]. In strong magnetic fields, the spin temperature is simply a measure of the populations of the nuclear Zeeman sublevels and is uniquely related to the spin polarization of the NSS. The lowest nuclear spin temperature reported for GaAs/AlGaAs QDs in strong fields was achieved in Ref. [8] and was approximately ±1.3 mK for $^{75}As$ nuclei in a longitudinal magnetic field of 4.5 T. This spin temperature corresponds to a nuclear polarization of about ±74%. In weak magnetic fields comparable to the local fields of nuclear spin–spin interactions, the spin temperature becomes particularly important as a characteristic of the coupled Zeeman and spin–spin energy reservoirs of the NSS. In particular, it determines the magnetic susceptibility of the NSS. As the spin temperature is lowered, the semiconductor NSS is predicted to undergo transitions to various spin-ordered states with substantial changes in the fluctuation spectrum [9, 10].

We present the results of an experimental study of dynamic nuclear polarization under nonresonant optical cooling in weak magnetic fields. We attribute the observed dynamic nuclear polarization to the hyperfine interaction between the nuclear spins and an optically oriented electron captured in the quantum dot following above-barrier excitation. Our experimental results demonstrate that the response of the system to a weak magnetic field is consistent with the establishment of a spin temperature in the nuclear spin system. We determined the nuclear local fields that limit the minimum spin temperature in experiments involving optical cooling and adiabatic demagnetization of the NSS. From the measurements, we estimated the nuclear spin temperature reached in the optical experiment without applying strong magnetic or electric fields.

## Sample and experimental methods

The sample studied in this work contained GaAs quantum dots formed between 20-nm-thick $Al_{0.15}Ga_{0.85}As$ barrier layers. The structure was grown on a silicon-doped GaAs substrate. The QDs were formed by filling self-assembled nanoholes with GaAs using molecular beam epitaxy. The nanoholes were produced on AlGaAs and AlAs surfaces during epitaxy by local droplet etching (LDE). The structure also contains a silicon $\delta$-layer grown 15 nm from the QD layer to control the QD size and density. Details of the growth mechanism for similar QDs and their microphotoluminescence spectra are given in Ref. [11].

The photoluminescence (PL) and PL polarization spectra were measured at 10 K (Fig. 1). A laser diode emitting at 671 nm provided circularly polarized optical excitation at a power of 3 mW. The spectra show that the degree of PL polarization detected at 767 nm (vertical line in Fig. 1) is about 22%. In III–V semiconductor structures, the high degree of PL polarization reflects the magnitude of the mean electron spin, which allows substantial nuclear fields to be obtained. The polarized PL signal was therefore detected at 767 nm in the subsequent DNP experiments.

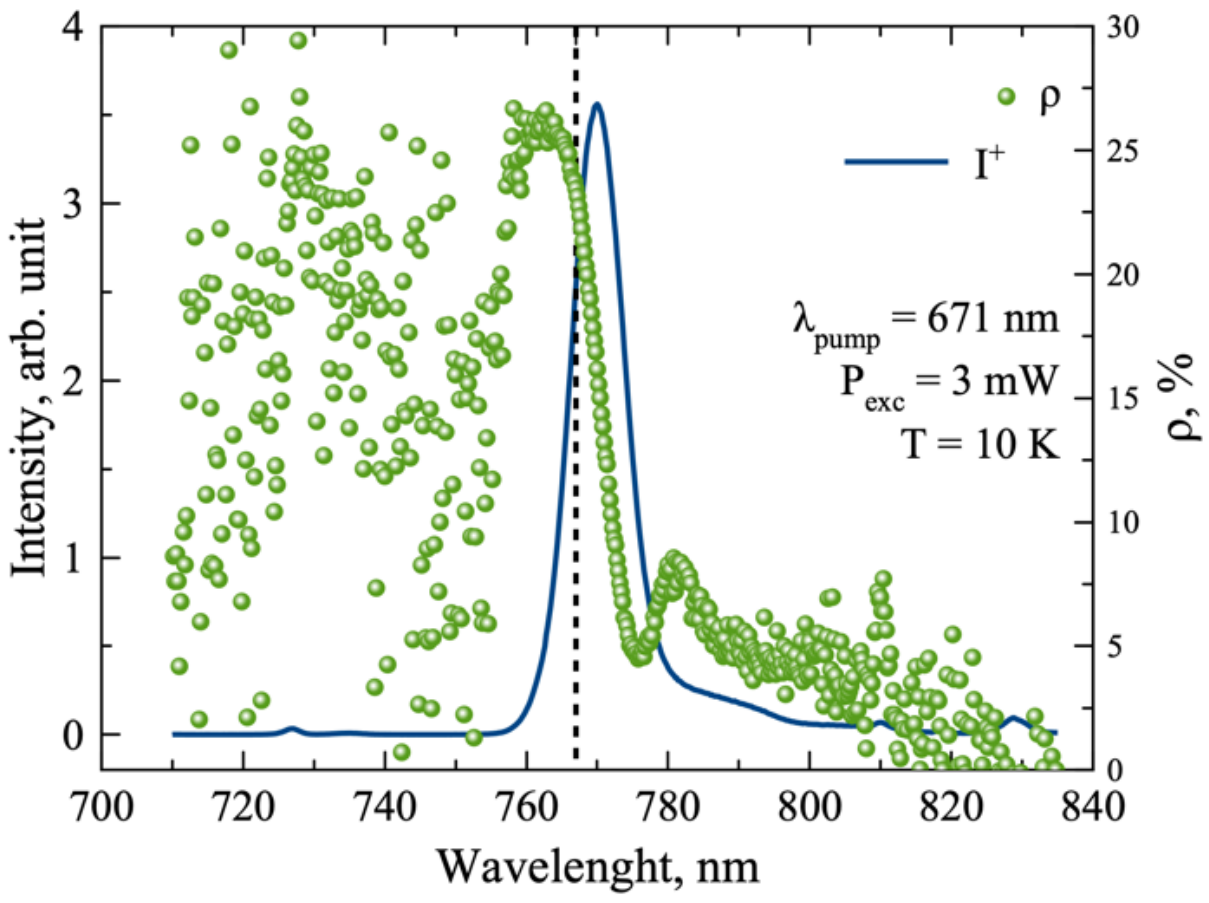

Figure 1. The line shows the polarized PL spectrum of the $GaAs/Al_{0.15}Ga_{0.85}As$ QD sample measured at a pump power of 3 mW. The points show the degree of circular polarization of the PL (right axis). The vertical dashed line marks the PL detection wavelength of 767 nm used in the subsequent measurements.

We also measured PL depolarization curve (Hanle curve) shown in Fig. 2. The sample was excited with circularly polarized light at 713 nm and a pump power of 5 mW. We detected the PL signal at 768 nm while sweeping the transverse magnetic field from −1700 to +1700 G. The Hanle curve was measured with the pump helicity modulated at 100 kHz using a photoelastic modulator (PEM) (blue line). A Lorentzian fit to the measured data (red dashed curve) gives an estimated half width of $B_{1/2} \approx 1700$ G. The nuclear field measurements were performed using a separate setup equipped with a magnet capable of generating fields up to 200 G. Over the field range common to both setups, the Hanle curve measured on this setup agreed well with the curve shown in Fig. 2.

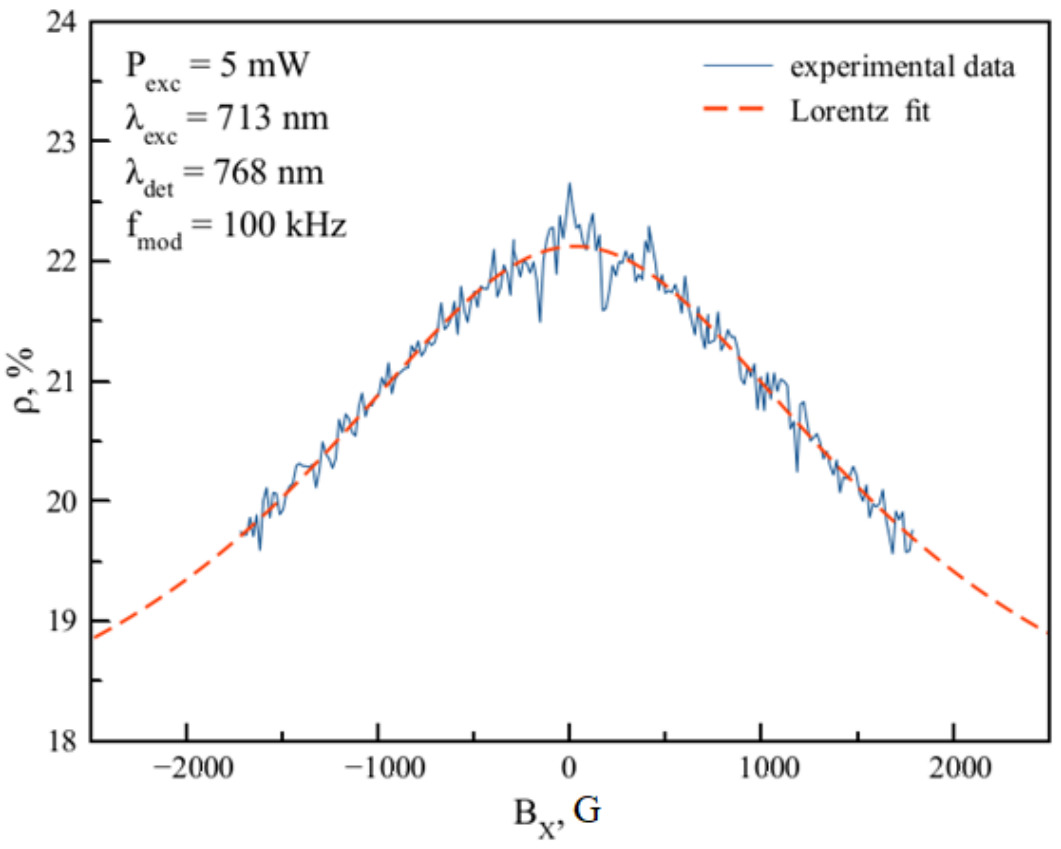

Figure 2. Hanle curve measured with the pump helicity modulated at 100 kHz (blue line). Dashed red line is the Lorentzian fit to the Hanle curve.

## Measurement of nuclear local fields

The local-field measurements were based on a two-stage optical protocol consisting of optical cooling of the NSS and measurement of the total nuclear field acting on the electron spins. To measure the nuclear local fields, we recorded the time dependence of the degree of PL polarization $\rho(t)$ with a time resolution of 1 s. This optical method also formed the basis of earlier measurements of nuclear local fields [12, 13, 14], spectra of the power absorbed from an alternating magnetic field by an optically cooled NSS [15, 16], and nuclear spin–lattice relaxation times [17, 18] in bulk n- and p-GaAs samples and in a CdTe-based quantum well.

During optical cooling, the structure was pumped with circularly polarized light in a longitudinal magnetic field $B_z$ for a given time $t_{pump}$. Through optical orientation [19], the circularly polarized pump produced a nonzero electron spin polarization, which was transferred to the NSS by the hyperfine interaction, polarizing the nuclei during the cooling stage. As a result of optical cooling NSS becomes polarized, and the state of NSS is characterized by an inverse spin temperature $\beta_i$ that depends on the cooling time and the longitudinal field. The next stage was the measurement of the nuclear field $B_N$ acting on the electrons. The longitudinal field was reduced to zero (adiabatic demagnetization of the NSS), and a transverse measurement field $B_x$ was then applied. In our experiments, this field was varied from fractions of a gauss to hundreds of gauss. The electron spins experience the total field $B_N + B_x$, which reduces their polarization in accordance with the Hanle curve. Demagnetization increased the inverse nuclear spin temperature to $\beta_f > \beta_i$. It then gradually decreases through nuclear spin–lattice relaxation as the NSS warms up and the electron spin polarization approaches the steady-state level corresponding to the transverse field $B_x$. Thus, the efficiency of optical cooling is characterized by the two inverse spin temperatures $\beta_i$ and $\beta_f$, reached by optical cooling alone and by optical cooling followed by adiabatic demagnetization, respectively. These quantities are related and are given by the following expressions:

$$\beta_f = \beta_i \sqrt{\frac{(B_z+B_e)^2+B_L^2}{B_x^2+B_L^2+B_e^2}} \tag{1}$$

$$\beta_i = f \frac{4}{\hbar\langle\gamma_N\rangle} \frac{(B_z+B_e)\langle S_z\rangle}{(B_z+B_e)^2+B_{KL}^2} \tag{2}$$

where $B_e$ is the effective magnetic field produced by polarized electrons (the Knight field), $B_L$ is the thermodynamic local field, $B_{KL}$ is the kinetic local field, f is the leakage factor, $\hbar$ is the reduced Planck constant, $\langle\gamma_N\rangle$ is the mean nuclear gyromagnetic ratio, and $\langle S_z\rangle$ is the mean projection of the electron spin onto the optical pumping axis z.

Equations (1) and (2) show that the inverse temperatures are determined by three fundamental quantities: the two nuclear local fields and the Knight field. The kinetic local field determines the efficiency of the initial optical cooling. An earlier study of nuclear spin dynamics in a CdTe quantum well [13] showed that optical cooling is most efficient in a longitudinal magnetic field equal to the kinetic local field, $B_z = B_{KL}$. The thermodynamic local field $B_L$ determines the lowest spin temperature achievable by optical cooling in a longitudinal magnetic field much stronger than the local fields, followed by adiabatic demagnetization of the NSS. During demagnetization, the field $B_z$ is reduced adiabatically to zero, leaving the nuclei in the local field and the Knight field. Thus, determining the minimum spin temperatures attainable with different optical orientation protocols requires knowledge of both the kinetic and the thermodynamic local fields.

The thermodynamic local field was previously measured in an epitaxial n-GaAs layer with weak residual strain [12] and in a GaAs:Mn sample with minimal strain [20]. Both local fields were determined in a CdTe/CdZnTe quantum well, where optical cooling was shown to be most efficient in a longitudinal field of the order of the kinetic local field [13].

In this work, we measured the local fields in a QD structure for the first time. We used the same techniques as in Refs. [12, 13].

The QD structure was placed in a closed-cycle cryostat and cooled to 10 K. Electromagnetic coils provided static magnetic fields along the growth axis $B_z$ (for optical cooling) and in the plane of the structure $B_x$ (for measuring the nuclear field via the Hanle effect). A laser diode emitting at 671 nm with a power of about 3 mW was used for excitation. The pump beam passed through a quarter-wave plate to produce circularly polarized excitation. The detected PL signal had a nonzero degree of polarization that reflected the mean electron spin. The signal passed through the detection optics and a spectrometer and was then recorded with an avalanche photodiode. A schematic of the experimental setup is given in Fig. 2 of Ref. [15].

An example of an experimental curve obtained with the two-stage protocol is shown by the blue points in Fig. 3. In this example, optical cooling lasted for $t_{pump} = 30\ s$ in a longitudinal field $B_z = 75\ G$. The degree of PL polarization was then at its maximum, which for this structure was $\rho_0 \sim 22\ \%$. The field $B_z$ was subsequently reduced adiabatically to zero, and a transverse measurement field $B_x$ was applied to measure the total nuclear field $B_N$ produced by optical cooling. In Fig. 3, the degree of PL polarization drops to $\rho \sim 16\ \%$ at the start of the measurement stage in a measurement field $B_x = 9.5\ G$. Over the remainder of the measurement (up to 70 s in this example), the degree of PL polarization recovers as the nuclear field relaxes.

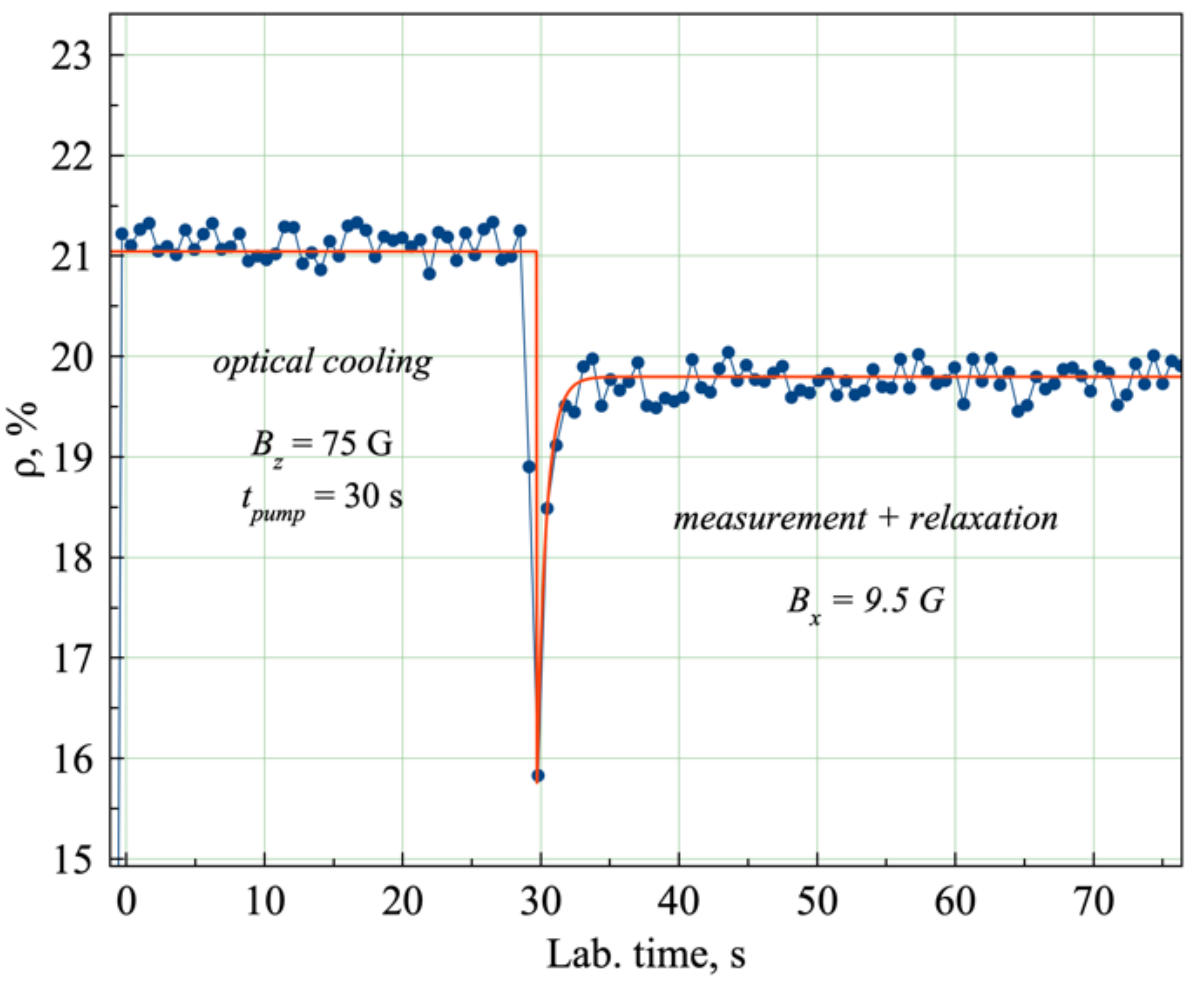

Figure 3. Time dependence of the degree of PL polarization in a measurement of the nuclear field in the GaAs QD structure (blue points). The red line is a fit to Eq. (3), with the nuclear field $B_N \sim 800$ G, spin-lattice relaxation time and steady-state field b as the fitting parameters.

To determine the nuclear field $B_N$ acting on the electron spins immediately after adiabatic demagnetization, each experimental curve obtained in this work was fitted to Eq. (3) (solid red line in Fig. 3):

$$\rho(t) = \frac{\rho_0 B_{1/2}^2}{B_{1/2}^2 + (B_X + b + (B_N - b) exp(-\frac{t - t_{pump}}{T_1}))^2} \tag{3}$$

Here *t* is the time elapsed since the start of optical pumping, $\rho_0$ is the degree of PL polarization at zero total transverse field, and $B_{1/2}$ is the half width at half maximum of the Hanle curve.

The fitting parameter were $B_N, b\ and\ T_1$. $B_N$ determines the depth of the dip in the degree of PL polarization at the start of the measurement stage. The parameter $b$ determines the steady-state degree of PL polarization during this stage. The time $T_1$ describes the rate of polarization recovery and is related to the spin–lattice relaxation time of the nuclear field. In the structure studied, this time depends linearly on $B_x$ and varies from 1 to 3 s as the field $B_x$ varies from 4 to 115 G.

## Measurement of the thermodynamic local field

To determine the thermodynamic local field, this protocol was applied at different measurement fields $B_x$: from 4 to 115 G. The optical cooling time and the longitudinal magnetic field were kept constant. The nuclear field was determined from each curve to obtain the dependence $B_N(B_x)$ (Fig. 4, blue and green points). Measurements were performed at two degrees of pump polarization, set by rotating the quarter-wave plate used to produce the polarized pump. Fitting this dependence to Eq. (4) gave a thermodynamic nuclear local field of $B_L \sim 14$ G in the GaAs QDs. Reducing the degree of polarization by half had practically no effect on the magnitude of the local field.

$$B_N = \frac{b_N \hbar <\gamma_N>}{k_b} \frac{I(I+1)}{3} B_x \beta \sqrt{\frac{B_L^2}{B_L^2 + B_x^2}} \tag{4}$$

Here $b_N$ is the Overhauser field at full nuclear polarization, and $k_b$ is the Boltzmann constant.

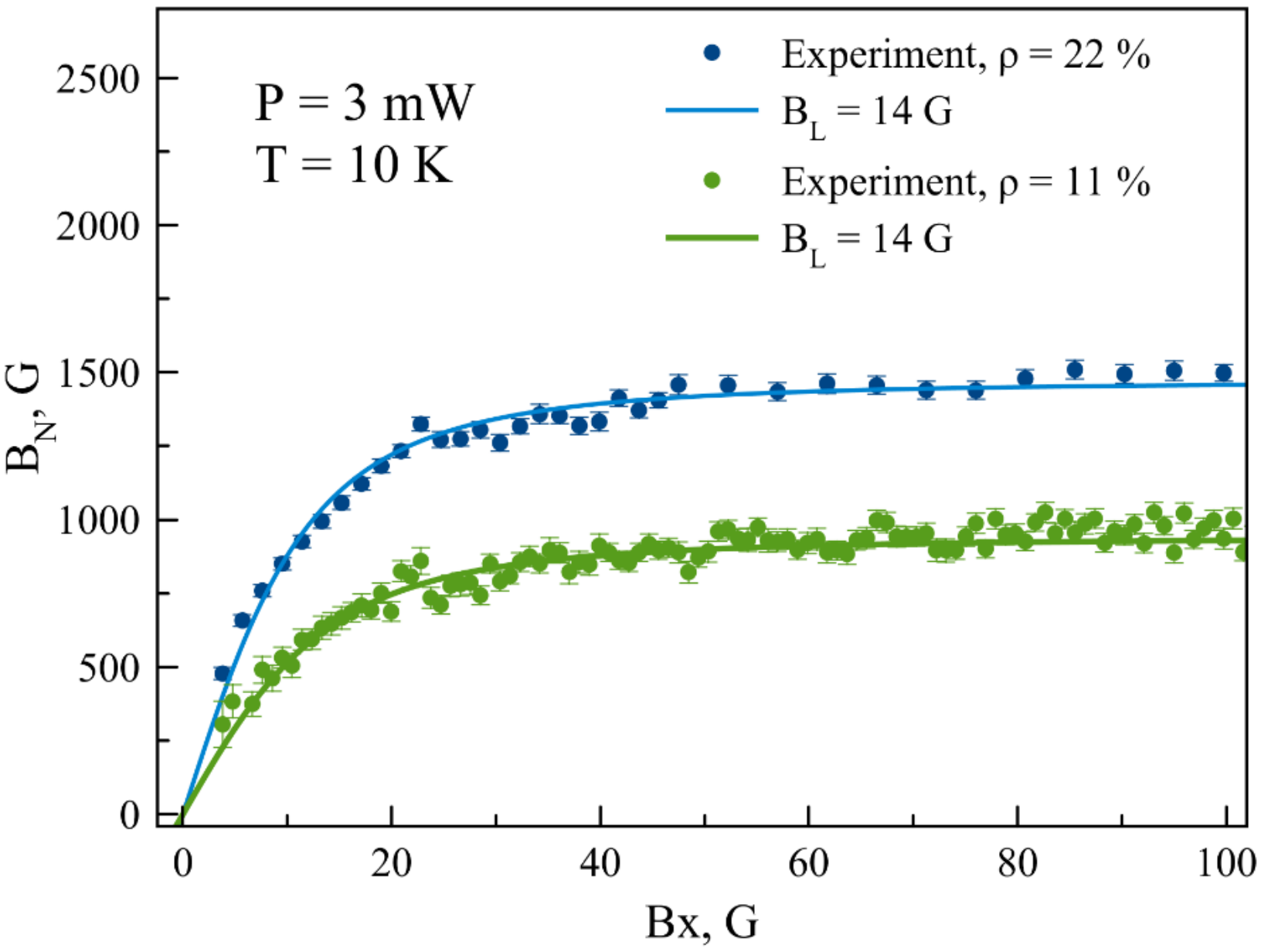

Figure 4. Dependences $B_N(B_x)$ obtained in two-stage experiments involving optical cooling of the NSS and measurement of the nuclear field $B_N$ in a transverse field $B_x$ (points). The measurements were performed at two degrees of PL polarization: ρ = 22% (blue points) and ρ = 11% (green points). The lines show fits to Eq. (4) with a thermodynamic nuclear local field of $B_L \sim 14$ G for the GaAs QD structure.

## Measurement of the kinetic local field

To measure the kinetic local field, we applied the optical protocol at different magnitudes and directions of the longitudinal magnetic field $B_z$, in which the NSS was optically cooled, ranging from −200 to 200 G. The optical cooling time was kept constant, and the measurement field was $B_x = 20$ G. As in the preceding experiment, the nuclear field was determined from each curve to obtain the dependence $B_N(B_z)$ (Fig. 5).

In an earlier study of the optical cooling efficiency of the NSS in a CdTe/CdZnTe quantum well, the kinetic local field was measured at different degrees of PL polarization to establish how the electron spin system affected its magnitude. The kinetic local field $B_{KL}$ was found to be independent of the degree of PL polarization, which is related to the mean electron spin polarization [13]. For the QD structure, the kinetic local field was also measured at two degrees of PL polarization: 22% (circles in Fig. 5) and 11% (crosses in Fig. 5).

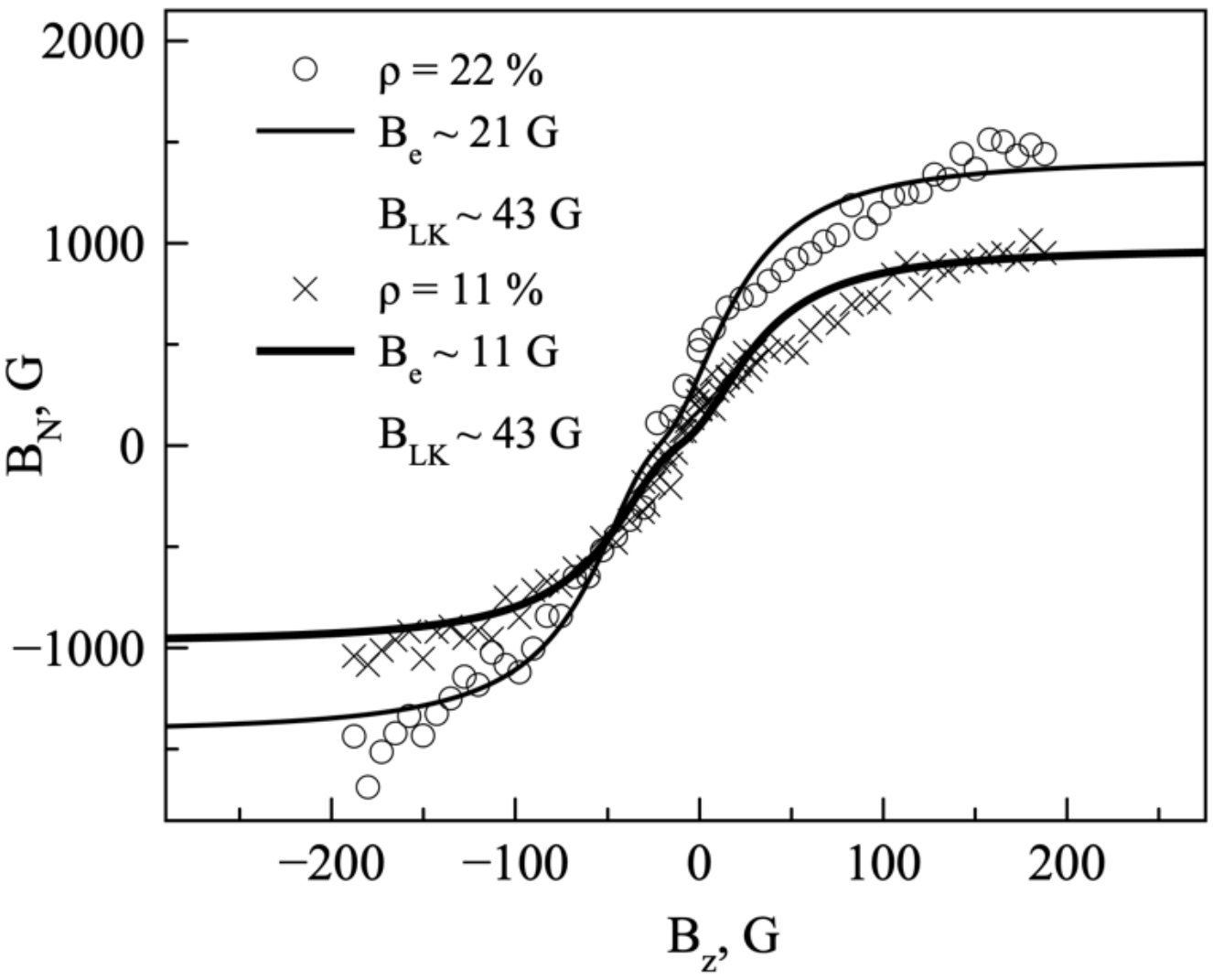

Figure 5. Dependences $B_N(B_z)$ obtained in two-stage experiments involving optical cooling of the NSS and measurement of the nuclear field $B_N$ in a transverse magnetic field $B_x$ at two degrees of PL polarization, $\rho = 22\%$ (circles) and $\rho = 11\ \%$ (crosses). The lines show fits of the experimental data to Eq. (5). The Knight field $\mathrm{B}_e$ and the kinetic local field $\mathrm{B}_{KL}$ were the fitting parameters.

The experimental dependences $B_N(B_z)$ were fitted to Eq. (5), with the Knight field $\mathrm{B}_e$ and the kinetic local field $\mathrm{B}_{KL} = \sqrt{\xi} B_L$ as fitting parameters. The fits showed that the kinetic local field is independent of the degree of PL polarization and is approximately $\mathrm{B}_{KL} \sim 43$ G. The Knight field was $\mathrm{B}_e \approx 21\ G$ and $\mathrm{B}_e \approx 11\ G$ for $\rho = 22\%$ and $\rho = 11\ \%$, respectively.

$$B_{Nx} = \frac{4(I+1)b_N\langle S_z\rangle}{3} \frac{B_z+B_e}{(B_z+B_e)^2+\xi B_L^2} \sqrt{\frac{(B_z+B_e)^2+B_L^2}{B_x^2+B_L^2}} \tag{5}$$

# Discussion

## Contributions to the local fields

Earlier work [12] showed that the thermodynamic local field includes contributions from nuclear spin–spin interactions (dipole–dipole and indirect interactions), the hyperfine interaction (the Knight field), and a quadrupolar contribution arising from electric field gradients:

$$B_L^2 = {B_L^{dd}}^2 + {B_L^{Kn}}^2 + {B_L^{Q}}^2 \tag{6}$$

The subscripts dd, Kn, and Q denote the contributions of internuclear spin–spin interactions, the Knight field, and the nuclear quadrupole interaction, respectively.

Expressions for these contributions were derived in Ref. [12]. For the strain-free GaAs/AlGaAs QDs studied here, the thermodynamic local field is $B_L \sim 14\ G$. For an ensemble of self-assembled InGaAs/GaAs QDs, the dipole–dipole local field was estimated in Ref. [21] to be about 2.2 G when quadrupolar effects were neglected. The dipole–dipole contribution to the local field in bulk GaAs was also calculated in Ref. [12], giving $\mathrm{B_L} = 0.8 \div 1.6$ G. Furthermore, reducing the electron polarization by half does not change the measured local field, indicating that the hyperfine contribution is small. It follows that quadrupolar interactions make the dominant contribution to the local field, $B_L^Q \approx 13 \div 14$ G.

This contribution may arise from the electric field produced by an electron or a hole in the QD, as well as from strain that breaks the cubic symmetry in the dot. The electric field gives the following contribution to the local field [12]:

$${B_L^Q}^2 = \frac{4I(I+1)-3}{20I^2(2I-1)^2} \frac{(e\langle QR_{14}\rangle E)^2}{\hbar^2\langle {\gamma_N}^2\rangle} \tag{7}$$

$$E(r) = \frac{e}{4\pi\varepsilon_0\varepsilon_r} \iiint \psi_{e/h}^2 \frac{(\vec{r}-\vec{r}\,')}{(\vec{r}-\vec{r}\,')^3} d^3r' \tag{8}$$

Here I = 3/2 is the spin of the $^{69}Ga$, $^{71}Ga$, and $^{75}As$ nuclei, e is the electron charge, Q is the nuclear quadrupole moment [22], $R_{14}$ is the coefficient relating the electric field to the electric field gradient induced at the nucleus [23], $\varepsilon_r = 12.9$ is the relative permittivity of GaAs, e is the electron charge, and $\varepsilon_0$ is the vacuum permittivity.

We assume that the electron or hole in the QD is localized near the minimum of the confining potential and that its wavefunction envelope can be described by the ground-state wavefunction of a harmonic oscillator:

$$\psi_{e/h}^2 = \frac{1}{\pi^{3/2}{a_\perp}^2 a_z} exp(-\frac{r_\perp^2}{{a_\perp}^2} - \frac{z^2}{{a_z}^2}) \tag{9}$$

In this case, the following analytical expression can be obtained for the electric field produced at an arbitrary point:

$$\overrightarrow{E_e}(r_\perp, z) = -\frac{e}{2\pi^{3/2}\varepsilon_0\varepsilon_r} \int_0^\infty \frac{\exp(-r_\perp^2/D_\perp - z^2/D_z)}{D_\perp \sqrt{D_z}} (\frac{r_\perp}{D_\perp}\overrightarrow{e_\perp} + \frac{z}{D_z}\overrightarrow{e_z}) du \tag{10}$$

$$D_\perp = u + a_\perp^2, \quad D_z = u + a_z^2 \tag{11}$$

We estimate the contribution to the local field for a nucleus in the z = 0 plane at a distance of 5, 10, or 15 nm from the QD axis. We use $a_\perp = 18$ nm and $a_z = 3$ nm from Ref. [8] (these values may need to be revised for our sample; smaller dimensions would give a larger field). The results are given in Table 1.

Table 1. Electric field $E_\perp$ and quadrupolar contribution to the local field $B_{LQ}$ produced by a charged particle localized in the QD.

| $r_\perp$, nm | $E_\perp$, V/cm | $B_{LQ}^2$, $G^2$ | $B_{LQ}$, G |
| --- | --- | --- | --- |
| 5 | −1 322 | 0.165 | 0.406 |
| 10 | −2 252 | 0.479 | 0.692 |
| 15 | −2 607 | 0.642 | 0.801 |

The presence of Al atoms in the barriers or a lattice mismatch can also break the cubic symmetry of the environment of the Ga and As nuclei. This gives rise to additional electric field gradients associated with strain in the material. The resulting contribution to the local field is given by

$${B_L^Q}^2 = \frac{4I(I+1)-3}{20I^2(2I-1)^2} \frac{(e\langle Q\rangle)^2}{\hbar^2\langle {\gamma_N}^2\rangle} \sum_{\alpha,n,m} x_\alpha V_{nm}^\alpha V_{mn}^\alpha \tag{12}$$

The index α labels the isotopes, $x_\alpha$ is the abundance of isotope α, and n and m label the components of the electric field gradient tensor $V^\alpha$. We can estimate the strain required to produce a local field of 14 G. To do so, we express $V_{nm}$ as the product of the strain and the gradient-elastic tensor. For cubic symmetry, this tensor is characterized by two constants, $\langle|S_{11}|\rangle$

= $23.1 \times 10^{21}$ V/m² and $\langle|S_{44}|\rangle = 28.5 \times 10^{21}$ V/m² [24, 25]. The expression ${B_L^Q}^2 \approx \frac{1}{15} \frac{(e\langle Q\rangle)^2}{\hbar^2\langle\gamma^2\rangle} S_{11}^2 \varepsilon^2$ then gives a local field of $B_L^Q \approx 14$ G for $\varepsilon \approx 4 \cdot 10^{-4}$. This strain estimate is close to the result of Ref. [26], where $\varepsilon$ was determined from the positions of the quadrupolar satellites in the NMR spectra.

## Discussion of the kinetic local field

The transfer of electron spin to the nuclear spin system through the hyperfine interaction has been actively studied since the middle of the last century. A well-known expression (2) relates the inverse spin temperature of the NSS reached during optical cooling to the mean electron spin $\langle S_e \rangle$ and the external field $B_z$ in which cooling takes place. We consider the kinetic local field $B_{KL}$, which determines the rate of energy relaxation in the dipole–dipole and quadrupolar energy reservoirs.

The thermodynamic and kinetic local fields are related through the dimensionless parameter $\xi$:

$$\mathrm{B}_{KL} = \sqrt{\xi} B_L \tag{13}$$

In Ref. [27], $\xi$ was calculated in the limit of a short electron spin correlation time for the case in which $B_{KL}$ is determined by direct dipole–dipole interactions between nuclei of the same isotope. When the nuclear system contains several magnetic isotopes, differences in their optical cooling rates and the quadrupole interaction can lead to variations in $\xi$ over the range 1–4 [13, 20].

Our experiments give $\xi \approx 9.4$, which substantially exceeds the expected value. In [28] and [2] authors considered cases in which heating of the spin–spin reservoir remains efficient in magnetic fields much stronger than the local fields, corresponding to large values of $B_{KL}$ and of the parameter $\xi$.

In Ref. [28], the authors analyzed DNP mediated by a donor-bound electron for an arbitrary ratio of the electron spin correlation time $\tau_c$ to the characteristic time for electron spin precession in the fluctuating nuclear field, $\omega_{Nf}^{-1}$. They showed that in the long-correlation-time regime, $\xi$ depends on the correlation time $\tau_c$ according to $\xi = 3 + (\omega_{Nf}\tau_c)^2$.

We estimate the electron precession frequency in the fluctuating nuclear field:

$$\omega_{Nf} \approx \frac{|\mu_B g_e \sqrt{\langle B^2 \rangle}|}{\hbar} \tag{14}$$

$$\langle B^2 \rangle = \frac{3}{2} \frac{16I(I+1)}{3N_L} \frac{\sum_j (A^j)^2}{(\mu_B g_e)^2} \tag{15}$$

$$N_L = \frac{8}{\upsilon_0} \left(\int |\psi_{e/h}|^4 d^3r\right)^{-1} \tag{16}$$

Here $\mu_B$ is the Bohr magneton, $g_e = -0.1$ [26, 29] is the electron g factor in the QD, and $A^j$ is the hyperfine constant of isotope j. For our choice of electron wavefunction, $N_L = \frac{8}{\upsilon_0}(2\pi)^{3/2} {a_\perp}^2 a_z \approx 6.8\ 10^5$. We then obtain $\sqrt{\langle B^2 \rangle} \approx 370\ G$ for the root-mean-square field and $\omega_{Nf} = 3.2\ 10^8\ rad/s$ for the frequency. At this angular frequency, the electron spin precession period is about 20 ns.

We can thus estimate the electron spin correlation time in the QD if we assume that this model applies to our sample. We obtain $\tau_c \approx 50$ ns. However, no separate experiments to determine the correlation time (for example, measurements of polarization recovery curves) were performed, so a direct comparison of this estimate with experimental data is not possible.

Another explanation for the enhanced kinetic local field $B_{\mathrm{KL}}$ in quantum dots is provided by the model proposed in Ref. [2] for single GaAs QDs. In this model, the features of DNP arise from the exciton fine structure. Nuclear polarization occurs when the exciton undergoes a transition from a bright to a dark state. The exchange splitting $\delta_0$ between these states reduces the rate of spin exchange between the nuclear and exciton systems. At the same time, relaxation of the spin–spin reservoir through fluctuations of the Knight field remains unsuppressed. The authors thus obtained the following expression for the kinetic local field, which in QDs can exceed its bulk value by a factor of several hundred:

$$B_{\mathrm{KL}} = \sqrt{\tilde{\tilde{\xi}}}\, B_L \simeq B_L \frac{\delta_0 \sqrt{\tau_b \tau_d}}{\hbar} \tag{17}$$

In this expression, $\tau_b$ and $\tau_d$ are the lifetimes of the bright and dark excitons, respectively.

The two models differ in the source of nuclear polarization. In the first case, it is an electron localized in the QD, and in the second, an exciton. Further experiments are needed to establish which mechanism predominates in the QD ensemble studied here.

## Estimate of the minimum nuclear spin temperature

The thermodynamic local field limits the minimum nuclear spin temperature attainable after adiabatic demagnetization of the NSS. The kinetic local field sets the optimum longitudinal magnetic field for optical cooling, i.e., the field at which the inverse spin temperature $\beta_i$ reaches its maximum. Using the equations (1) and

$$B_N = \sum_k b_{N,k} \langle I_k \rangle = \sum_k b_{N,k} \frac{I(I+1)}{3} \hbar \gamma_{N,k} \beta B_x \tag{18}$$

we can estimate the maximum inverse nuclear spin temperatures $\beta_i$ and $\beta_f$, reached under the conditions of the optical experiment.

We compare two cooling regimes. In the first case, the NSS is cooled in a field such that $B_z + B_e \approx B_{KL}$, and in the second, in a field $B_z$ greater than $B_{KL}$. We compare the spin temperatures attainable before and after adiabatic demagnetization ($\theta_i$ and $\theta_f$, respectively), as well as the temperature attainable upon demagnetization to the local field, $\theta_{min}$. In the first case, the fields were $B_x = 19$ G, $B_z + B_e = 43$ G, $B_e = 22$ G, and $B_N = 710$ G. In the second case, $B_x = 19$ G, $B_z = 100$ G, and $B_N = 1180$ G. The results are given in Table 2.

**Table 2.** Nuclear spin temperatures reached during optical cooling of the NSS.

| Fields, G | $\theta_i$, μK | $\theta_f$, μK | $\theta_{min}$, μK |
| --- | --- | --- | --- |
| $B_z = 43$, $B_N = 710$ | 83 | 53 | 28 |
| $B_z = 100$, $B_N = 1180$ | 136 | 32 | 15 |

In Ref. [8], where similar QDs were studied, a nuclear polarization of about 80% was reached, corresponding to a nuclear spin temperature of about 2 mK in a field of 8.0 T. Assuming that the local field in those QDs was the same as in our sample, $B_L = 14$ G, a formal estimate gives a temperature of about 0.35 μK after adiabatic demagnetization to zero external field.

# Conclusions

Our experiments demonstrate that spin temperature in the microkelvin range establishes as a result of optical pumping in droplet GaAs/AlGaAs quantum dots at low or zero external magnetic field. The spin temperature can be further reduced by adiabatic demagnetization.

The thermodynamic and kinetic local fields of the nuclear spin system are determined from the PL polarization dynamics in the ensemble of QDs. Their values are $B_L = 14$ G and $B_{KL} = 43$ G, respectively. Both fields remain unchanged when the PL polarization is reduced from 22% to 11%. At the same time, the Knight field decreases from approximately 21 to 11 G. The weak dependence of the thermodynamic local field on PL polarization indicates that the quadrupolar contribution predominates. We estimate that a field of this magnitude can arise from a strain of order $\varepsilon \approx 4 \times 10^{-4}$.

The ratio of the measured fields corresponds to a parameter $\xi \approx 9.4$. Such a large difference between the kinetic and thermodynamic local fields cannot be explained by the complex composition of the spin system or by the effect of quadrupolar interactions. The enhanced kinetic local field may arise either from the system entering the long-correlation-time regime or from the suppression of hyperfine transitions between bright and dark exciton states by their exchange splitting.

# Acknowledgments

This work was supported by the Russian Science Foundation (Grant No. 25-22-00259).

# Appendix. Estimation of the Knight field

The Knight field produced by an electron at a nucleus of isotope k is given by

$$B_e^k(r_\perp, z) = \frac{A^k \upsilon_0}{\hbar \gamma_N^k} |\psi_e(r_\perp, z)|^2 \langle S_e \rangle \tag{19}$$

Here $\upsilon_0$ is the primitive cell volume.

Substituting the squared modulus of the envelope function into this expression gives

$$B_e^k(r_\perp, z) = \frac{A^k \upsilon_0}{\hbar \gamma_N^k} \frac{\langle S_e \rangle}{\pi^{3/2} {a_\perp}^2 a_z} exp(-\frac{r_\perp^2}{{a_\perp}^2} - \frac{z^2}{{a_z}^2}) \tag{20}$$

In the experiment, the degree of PL polarization reaches 22% when the sample is pumped with circularly polarized light. Assuming excitation of both light-hole and heavy-hole transitions and detection of only the heavy-hole emission, this corresponds to $S_e = 0.11$. The corresponding Knight fields are given in Table A1.

Table A1. Isotope-specific Knight fields at the quantum dot center.

| Isotope | Knight field at the center (0, 0), G |
| --- | --- |
| $^{69}Ga$ | $84.9\ \langle S_e \rangle$ |
| $^{71}Ga$ | $84.9\ \langle S_e \rangle$ |
| $^{75}As$ | $120.0\ \langle S_e \rangle$ |

We average the expression using the electron density $|\psi_e(r_\perp, z)|^2$ as the weight to obtain the mean Knight field. For a Gaussian electron density, this amounts to multiplying the field at the QD center by a factor of $2^{-3/2} \approx 0.35$. For an electron polarization of $S_e = 0.11$, we obtain the following mean Knight fields (Table A2).

Table A2. Mean Knight fields for the three isotopes at $\langle S_e \rangle = 0.11$.

| Isotope | $\langle B_e \rangle$, G |
| --- | --- |
| $^{69}Ga$ | 3,3 |
| $^{71}Ga$ | 3,3 |
| $^{75}As$ | 4.7 |

For $\langle S_e \rangle = 0.12$ and $a_z = 3$ nm, the field averaged over the electron density and the isotopes is 4.35 G for $a_\perp = 18$ nm. A value of 20 G corresponds to $a_\perp \approx 8$ nm.